\documentclass[amsmath,trackchanges,twocolumn]{aastex702}
\shorttitle{LSP phenomenon in HD\,56159}
\shortauthors{Kołaczek-Szymański et al.}
\received{December 9, 2026}
\revised{Month Day, Year}
\accepted{Month Day, Year}
\submitjournal{ApJ}
\begin{document}

\title{The Long Secondary Period in HD\,56159 Cannot Be Caused by an Orbiting Companion}

\author[0000-0003-2244-1512]{Piotr A. Kołaczek-Szymański}
\affiliation{Astronomical Observatory, University of Warsaw, Al. Ujazdowskie 4, 00-478 Warsaw, Poland}
\affiliation{Astronomical Institute, University of Wrocław, Mikołaja Kopernika 11, 51-622 Wrocław, Poland}
\email[show]{piotr.kolaczek-szymanski@uwr.edu.pl}
\correspondingauthor{Piotr A. Kołaczek-Szymański}

\author[0000-0002-6212-7221]{Patryk Iwanek}
\affiliation{Astronomical Observatory, University of Warsaw, Al. Ujazdowskie 4, 00-478 Warsaw, Poland}
\email{email@email.pl}

\author[0000-0001-9439-604X]{Dorota M. Skowron}
\affiliation{Astronomical Observatory, University of Warsaw, Al. Ujazdowskie 4, 00-478 Warsaw, Poland}
\email{email@email.pl}

\author[0000-0002-7777-0842]{Igor Soszy{\'n}ski}
\affiliation{Astronomical Observatory, University of Warsaw, Al. Ujazdowskie 4, 00-478 Warsaw, Poland}
\email{email@email.pl}

\author[0000-0002-6495-0676]{Grzegorz Pojmański}
\affiliation{Astronomical Observatory, University of Warsaw, Al. Ujazdowskie 4, 00-478 Warsaw, Poland}
\email{email@email.pl}

\author[0000-0002-9658-6151]{Łukasz Wyrzykowski}
\affiliation{Astrophysics Division, National Centre for Nuclear Research, Pasteura 7, 02-093 Warsaw, Poland}
\affiliation{Astronomical Observatory, University of Warsaw, Al. Ujazdowskie 4, 00-478 Warsaw, Poland}
\affiliation{European Astronomical Society of Small Telescopes (EASST.eu)}
\email{email@email.pl}

\begin{abstract}
Long secondary periods (LSPs) affect at least a third of luminous red giants and supergiants, yet their origin has remained elusive for nearly a century. A leading explanation invokes a low-mass companion whose orbital period equals the LSP. We present a star in which this scenario cannot work. HD\,56159, one of the nearest ($d \approx 500$\,pc) and brightest ($V \approx 7$\,mag) Galactic LSP stars, shows a 302-d LSP and an unusually high {\it Gaia} RUWE of $\approx 7$. A joint fit to its {\it Gaia} DR4 epoch radial velocities and along-scan astrometry reveals the culprit -- a roughly solar-mass star on an $858.8 \pm 1.1$\,d orbit, only $\approx 2.5$\,AU from the red giant. This companion is unrelated to the LSP, and it leaves no room for one that is. We argue that any body orbiting the giant with the LSP period would be dynamically unstable. HD\,56159 is thus the first LSP star for which the binary hypothesis can be firmly ruled out on dynamical grounds. Either LSPs have more than one cause, despite the striking uniformity of their light and radial velocity curves, or LSP catalogs may harbor impostors. Either way, the LSP puzzle has just deepened.
\end{abstract}



\section{Introduction}\label{sec:introduction}
Despite the fact that the long secondary period (LSP) phenomenon is commonly observed in at least one-third of all luminous red giants and red supergiants \citep[e.g.,][and references therein]{2022pas..conf..154S}, it has not received a convincing explanation since its discovery almost a century ago \citep{oconnell1933}. The debate is still ongoing and far from over, as best evidenced by the most recent articles that address this issue \citep[e.g.,][to name just a few]{jadlovský2026longsecondaryperiodred,2026A&A...715A.215P,2026arXiv261107018S,2026ApJ..1008..154I,2026PASP..138e4202S}. Although it sounds like a \emph{cliché} that has been circulated across many papers, it remains true that there are two competing explanations, which seem to be the most probable.

One hypothesis explains the photometric LSP signal by the presence of a sub-stellar (or very low-mass stellar) secondary component on an eccentric, close orbit with an orbital period exactly equal to the LSP \citep[e.g.,][and references therein]{wood1999,soszynski2021,decin2025}. Due to gravitational interactions, the secondary component trails a dusty tail behind it, which, under suitable geometric conditions, can periodically obscure the disk of the primary component (i.e., the red giant), producing characteristic ``eclipses'' in the light curve, which we register as the LSP phenomenon\footnote{A concise, illustrated description of the LSP phenomenon is conveniently presented in the \emph{OGLE Atlas of Variable Stars} at the following link: \url{https://ogle.astrouw.edu.pl/atlas/LSPs.html}. Accessed on December 9, 2026. }. There are two particularly convincing pieces of evidence supporting the validity of this hypothesis, at least for part of the LSP variables. The first is the presence of a pair of eclipses per one LSP cycle in the mid-infrared Wide-field Infrared Survey Explorer (WISE) W1- and W2-passband light curves of selected LSP stars \citep{soszynski2021}. The second is the discrete component in the distribution of the ratio of the LSP to the dominant pulsation period. \cite{2026arXiv261000471K} showed that this ratio takes integer values, mainly equal to the numbers 7, 8 and 9, much more often than by chance. This intriguing observation can naturally be interpreted as the presence of tidally excited oscillations \citep[TEOs; see][and references therein]{fuller2017}, which by definition can occur only in binary systems. The aforementioned authors present CZ\,Tucanae as a prominent candidate for an LSP star hosting a TEO with a period exactly 8 times shorter than its LSP.

A competing hypothesis focuses on the possibility that evolved stars with extended convective envelopes host the so-called oscillatory convective modes with dipole geometry \citep[i.e., spherical harmonic degree $\ell=1$; see][and references therein]{saio2015,takayama2020}. These are modes that have no adiabatic counterparts and occur only under the extremely non-adiabatic conditions present in the outer envelope layers of asymptotic giant branch (AGB) stars and the red giant branch (RGB) tip. They are characterized by potentially large photospheric amplitudes and by real and imaginary eigenfrequencies that are comparable in magnitude. Recently, \cite{courtneybarrer2026}, using their own interferometric observations, have argued that this type of pulsation better fits the behavior of the bright LSP star RT\,Pavonis, than the hypothesis involving binarity. In their follow-up study, \cite{2026A&A...709L...2C} argue that signatures of oscillatory convective modes with a highly tilted pulsation axis are visible in the Optical Gravitational Lensing Experiment (OGLE) light curves of LSP stars. We note, however, that their classification of LSP stars was based solely on periods, without taking into account the crucial aspect of light curve morphology.

A legitimate question arises as to whether LSP variables as a whole must necessarily share a single physical mechanism \citep[as recently recalled by][]{2026A&A...709L...2C}. For instance -- are all LSP variables binary systems with sub-stellar companions trailed by an extended cloud of dust? Certainly, the revolution in data availability brought by {\it Gaia} DR4 \citep{2016A&A...595A...1G,gaiadr4}, with its wealth of homogeneous light curves, time-series spectroscopy, time-series astrometry, and derived quantities, will aid in answering this question and break the current impasse.

By analyzing the {\it Gaia} DR4 radial velocity (RV) curves and along-scan (AL) time-resolved astrometry of nearby LSP stars, we noticed that one of them, HD\,56159 \citep{iwanek2025}, has a close stellar companion that leaves a clear imprint in both of these datasets. The problem is that the companion has an orbital period significantly different from the LSP in HD\,56159. Drawing on the criteria for long-term dynamical stability of triple systems, we argue that the LSP phenomenon in HD\,56159 cannot be caused by the presence of any body with an orbital period equal to (or even roughly similar to) the LSP of this red giant. HD\,56159 is therefore the first LSP star for which the binary hypothesis for LSP formation can be definitively ruled out on dynamical grounds. Although our work focuses on a single variable of this kind, the conclusions it yields are far more universal than might appear at first glance.

\section{HD\,56159 and its LSP}\label{sec:hd56159}

\begin{figure}[ht!]
\centering
\includegraphics[scale=0.95]{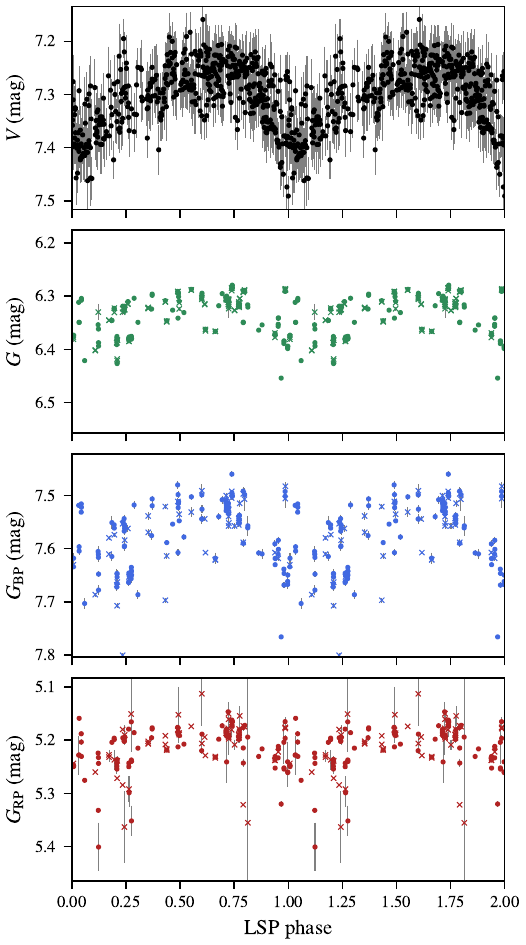}
\caption{Light curves of HD\,56159 phased with $P_{\rm LSP}=302$\,d. ASAS $V$-band photometry (top) and {\it Gaia} DR4 $G$, $G_{\rm BP}$, and $G_{\rm RP}$ epoch photometry (three bottom panels). Phase zero corresponds to minimum brightness in ASAS data, HJD\,2\,452\,787.7. In the {\it Gaia} panels, dots mark the epochs accepted by the {\it Gaia} variability pipeline, while crosses mark the rejected ones. All panels span the same magnitude range of 0.5\,mag.}
\label{fig:LC_phased_LSP}
\end{figure}

HD\,56159 ({\it Gaia} DR4 2927947792030206976; ASAS 071504-2246.6) is one of the closest (parallax distance of $d\approx500$\,pc; Table~\ref{tab:summary}) and brightest (Johnson $V\approx7$\,mag) Galactic LSP stars. Located relatively close to the Galactic plane ($l\approx235.85^\circ$, $b\approx-5.28^\circ$), this variable was classified by \cite{houk1988} as a red giant of spectral type M1/2\,III. HD \,56159 was first recognized as a candidate for a long-period variable based on {\it Gaia} DR3 data \citep{lebzelter2023}. The period reported there is about 313\,d, but it carries a very large uncertainty. It was only recently that \cite{iwanek2025} independently verified and confirmed the LSP feature in this red giant after analyzing much longer light curves from the All Sky Automated Survey \citep[ASAS;][]{pojmanski1997,pojmanski2002}, reporting an LSP of $P_{\rm LSP}=300.51$\,d. We noted, however, that a period of 302\,d both phases the data well and removes the phase shift between the {\it Gaia} and ASAS data. For this reason, throughout the paper we use $P_{\rm LSP}=302$\,d as the final value. The ASAS light curves from \cite{iwanek2025} and the {\it Gaia} DR4 light curves, phase-folded with this period, are shown in Fig.~\ref{fig:LC_phased_LSP}. The ASAS data reveal the clear presence of a typical asymmetric LSP signal \citep[e.g.,][]{soszynski2014}, which is also visible, albeit more weakly, in the {\it Gaia} DR4 photometry. On top of the LSP signal, ASAS data also show the pulsation period of $P_{\rm puls}=22.81$~d. Although the ASAS observations presented here are separated from the {\it Gaia} measurements by about 5 years, the LSP feature retains its phase.

While the period and light curve morphology are the primary criteria for identifying an LSP, its position in the period-luminosity (PL) diagram can provide additional support for this classification. Therefore, we also compared the location of HD\,56159 with the OGLE PL sequences \citep{soszynski2007} using the Wesenheit index $W_{JK} = K - 0.686(J-K)$ and PL linear relations of the form $W_{JK}=\alpha\left(\log (P/{\rm d})-2.0\right)+\beta$, where $\alpha$ and $\beta$ are fitted coefficients. Recalling that HD\,56159 is a Galactic target, we converted all PL relations to absolute magnitudes using the Large Magellanic Cloud distance modulus of 18.477\,mag \citep{pietrzynski2019}. For HD\,56159, we adopted the apparent $J$ and $K$ magnitudes from the Two Micron All Sky Survey (2MASS) Point Source Catalog \citep{skrutskie2006}, $J = 3.813$\,mag and $K = 2.599$\,mag. The distance to HD\,56159 equal to $501$\,pc (Table~\ref{tab:summary}), corresponding to the distance modulus of 8.50\,mag, yields $M_{W_{JK}}=-6.73$\,mag. We quantified deviations of HD\,56159's $P_{\rm LSP}$ and $P_{\rm puls}$ from individual PL sequences with $n_\sigma\equiv[M_{W_{JK}}-M_{W_{JK},\rm PL}(P)]/\sigma_{\rm rel}$, where $M_{W_{JK},\rm PL}$ is the absolute magnitude calculated from one of the PL relations. We also assumed sequence scatter $\sigma_{\rm rel}$ of 0.10, 0.25, 0.30, and 0.35\,mag for OGLE Small Amplitude Red Giants (OSARGs), Mira/SRV, LSP, and ellipsoidal variables, respectively.

The pulsation period of HD\,56159 is consistent with the OSARG AGB $\mathrm{a}_3$ sequence ($n_\sigma=+0.7$), while its $P_{\rm LSP}$ lies substantially below the Mira/SRV relations ($n_\sigma=+8$ to $+15$) and closer to the LSP O-rich D sequence ($n_\sigma=-1.5$). We conclude that both the morphology of the light curve and the position in the PL diagram consistently indicate that the longer period observed in HD\,56159 is an LSP.

In the context of {\it Gaia}, HD\,56159 vividly stands out among the other nearby LSP stars due to an outlying ${\rm RUWE}\approx7$, far above the value of $\approx1.4$ commonly used to separate well-behaved single-star astrometric solutions from ``problematic'' ones \citep[e.g.,][]{lindegren2018}. As shown in the next section, this is a signature of HD\,56159 binarity. In the {\it Gaia} DR4 catalog, the star has an \texttt{nss\_two\_body\_orbit} solution (\texttt{solution\_type=`Orbital'}, \texttt{subtype=`Elliptical'}).

\section{Joint fit to Gaia DR4 RVs and time-series astrometry}\label{sec:gaiadr4}
\begin{figure*}[ht!]
\includegraphics[scale=1.0]{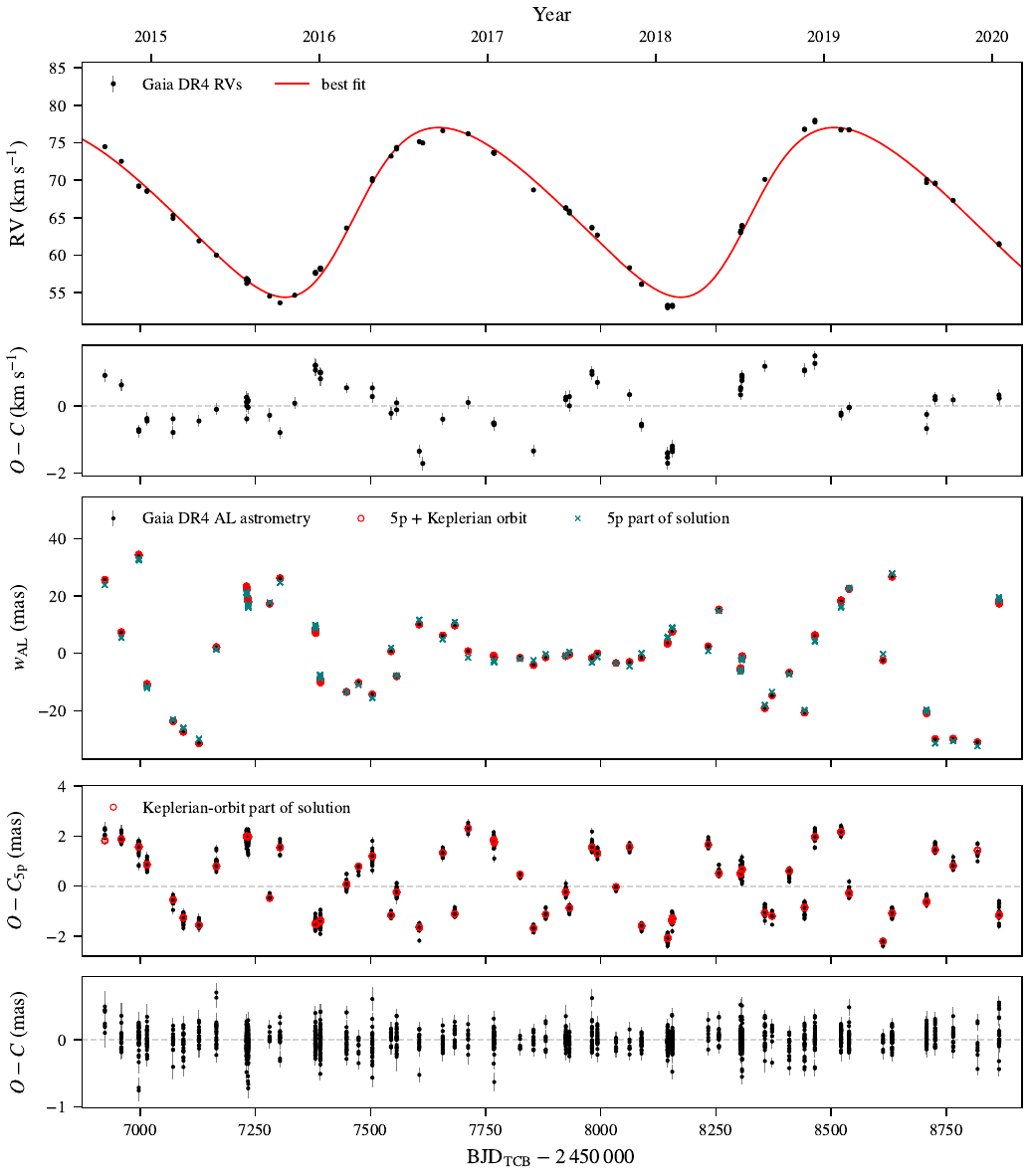}
\caption{Simultaneous fit of the \textit{Gaia} DR4 RVs and AL astrometry of HD\,56159. From top to bottom: RVs with the best-fitting model; RV residuals; AL abscissae $w_{\rm AL}$ of the individual CCD observations used in the fit, together with the full model, i.e., five-parameter (5p) astrometric solution plus Keplerian orbit (red circles) and its 5p part alone (teal crosses); AL residuals with respect to the 5p part, $O-C_{\rm 5p}$, compared with the orbital part of the model (red circles); and AL residuals with respect to the full model. Because the AL abscissae depend on the scan direction, the astrometric model is shown at the observed epochs instead of as a continuous curve. Error bars are the formal uncertainties and do not include the jitter terms.}
\label{fig:joint_fit}
\end{figure*}

Figure~\ref{fig:joint_fit} shows both the RV curve and the {\it Gaia} DR4 time-series astrometry for HD\,56159. In particular, the RV curve shows variations with a period of about 860\,d, much longer than the LSP (302\,d), with a total range of about 20\,km\,s$^{-1}$ (top panel). This latter value is clearly larger than typical for LSP variables \citep[e.g.,][]{2026arXiv261107018S}, so it can be expected to be caused by a companion of stellar mass. In parallel with the RVs, the AL astrometric residuals, after subtracting the standard parallactic motion plus proper motion model, show a significant scatter with a range as large as 4\,mas (second panel from the bottom). These residuals are also periodic, with a period consistent with the one seen in the RV curve. HD\,56159 is therefore an SB1-type binary system with a photocentric orbit. Because of the hegemonic luminosity of the red giant in HD\,56159, followed by its SB1 nature, we can assume with high accuracy that the orbital motion of the photocenter corresponds solely to the orbital motion of the primary component.

\begin{deluxetable}{llcl}
\tablewidth{0pt}
\tablecaption{Joint fit parameters. \label{tab:summary}}
\tablehead{
\colhead{Parameter} & \colhead{Symbol} & \colhead{Unit} & \colhead{Value}
}
\startdata
Right-ascension offset&$\Delta\alpha^{*}$                            & mas                                    & $-0.290 \pm 0.030$ \\
Declination offset&$\Delta\delta$                                & mas                                    & $0.655 \pm 0.019$ \\  
Parallax&$\varpi$                                      & mas                                    & $1.996 \pm 0.016$ \\   
Proper motion in right ascension&$\mu_{\alpha^{*}}$                            & mas\,yr$^{-1}$                         & $-4.6491^{+0.0060}_{-0.0061}$ \\   
Proper motion in declination&$\mu_{\delta}$                                & mas\,yr$^{-1}$                         & $14.3509 \pm 0.0070$ \\  
Orbital period&$P_{\rm orb}$                                           & d                                      & $858.8 \pm 1.1$ \\  
Orbital eccentricity&$e$                                           & --                                     & $0.1852 \pm 0.0086$ \\   
Time of periastron passage&$T_{\rm p}$                                   & BJD$_{\rm TCB}$                        & $2458300.2^{+6.2}_{-6.1}$ \\
Argument of periastron&$\omega$                                      & deg                                    & $252.4^{+2.7}_{-2.6}$ \\   
Semi-major axis of photocentric orbit&$a_{0}$                                       & mas                                    & $2.224^{+0.014}_{-0.013}$ \\   
Orbital inclination&$i$                                           & deg                                    & $124.86^{+0.56}_{-0.55}$ \\   
Position angle of the ascending node&$\Omega$                                      & deg                                    & $273.91^{+0.59}_{-0.58}$ \\  
RV semi-amplitude&$K_1$                                         & km\,s$^{-1}$                           & $11.32 \pm 0.18$ \\   
Systemic velocity&$\gamma$                                      & km\,s$^{-1}$                           & $66.35 \pm 0.12$ \\   
Astrometric jitter term&$s_{\rm AL}$                                  & mas                                    & $0.0763^{+0.0059}_{-0.0055}$ \\   
RV jitter term&$s_{\rm RV}$                                  & km\,s$^{-1}$                           & $0.787^{+0.107}_{-0.088}$ \\
% --- derived quantities ---
\noalign{\smallskip}
\hline
\noalign{\smallskip}
Parallax distance&$1/\varpi$                                    & pc                                     & $501.0 \pm 4.0\ (^\ast)$ \\ 
Semi-major axis of photocentric orbit&$a_{0}/\varpi$                                & AU                                     & $1.114 \pm 0.011\ (^\ast)$ \\
---&$a_{1}\sin i$                                 & AU                                     & $0.878 \pm 0.014\ (^\ast)$ \\
---&$a_{1}/a_{0}$                                 & --                                     & $0.960 \pm 0.020\ (^\ast)$ \\
Mass function&$f(M) = (M_{2}\sin i)^{3}/(M_{1}+M_{2})^{2}$  & ${\rm M}_{\odot}$                            & $0.1224^{+0.0059}_{-0.0058}\ (^\ast)$ \\
---&$f(M)/\sin^{3} i = M_{2}^{3}/(M_{1}+M_{2})^{2}$ & ${\rm M}_{\odot}$                            & $0.222 \pm 0.011\ (^\ast)$ \\
\enddata
\tablecomments{$\Delta\alpha^\ast$ and $\Delta\delta$ are measured from the {\it Gaia} DR4 reference position at J2017.5. $(^\ast)$ Derived parameters.}
\end{deluxetable}

As we mention above, an orbital solution for HD\,56159 already exists in {\it Gaia} DR4. However, it is based on the astrometry alone, neglecting the RV curve. We therefore fitted the 89 \textit{Gaia} DR4 epoch RVs and the AL epoch astrometry of HD\,56159 simultaneously. Because each \textit{Gaia} astrometric measurement is one-dimensional, we modeled the AL abscissae $w_{\rm AL}$ of the individual CCD observations directly, following the formalism of the \textit{Gaia} astrometric and non-single-star processing \citep{Lindegren2012,Halbwachs2023,Holl2023,GaiaPanuzzo2024}:
\begin{eqnarray}
w_{\rm AL} & = & \Delta\alpha^{*}\sin\theta + \Delta\delta\cos\theta + \varpi f_{\rm AL} \nonumber\\
  &   & +\,\left(\mu_{\alpha^{*}}\sin\theta + \mu_{\delta}\cos\theta\right)\tau \nonumber\\
  &   & +\,(BX + GY)\sin\theta + (AX + FY)\cos\theta ,
\label{eq:al}
\end{eqnarray}
where $\theta$ is the scan position angle, $f_{\rm AL}$ the AL parallax factor, $\tau$ the time from the reference epoch J2017.5, and $X$, $Y$ the elliptical rectangular coordinates. The first four terms form the five-parameter solution with the offsets $\Delta\alpha^{*}$ and $\Delta\delta$ from the reference position of the epoch astrometry, the parallax $\varpi$, and the proper motion ($\mu_{\alpha^{*}}$, $\mu_{\delta}$). The remaining terms describe the photocentric orbit through the Thiele-Innes constants $A$, $B$, $F$, $G$ \citep[defined as in][]{Halbwachs2023}, which depend on the photocentric semi-major axis $a_0$, the argument of periastron $\omega$, the orbital inclination $i$, and the position angle of the node $\Omega$. The RVs were described by a Keplerian RV curve with semi-amplitude $K_1$ and systemic velocity $\gamma$. The period $P_{\rm orb}$, eccentricity $e$, time of periastron $T_{\rm p}$, and $\omega$ are common to both data sets. Because the photocenter moves in phase with the giant, and the RVs resolve the ambiguity between the ascending and descending node, $\Omega$ thus refers to the node at which the giant recedes from the observer. We deliberately did not couple $K_1$ to $a_0$ to perform the following check. If the companion contributes light, the photocentric orbit is smaller than the orbit of the giant \citep{vandeKamp1975}, so the ratio $a_1/a_0$ derived from $K_1$ and $a_0$ provides an independent test of the orbital interpretation. Perspective acceleration and light-travel-time effects are negligible in the case of HD\,56159, so we neglected them.

\begin{figure*}[ht!]
\centering
\includegraphics[scale=0.95]{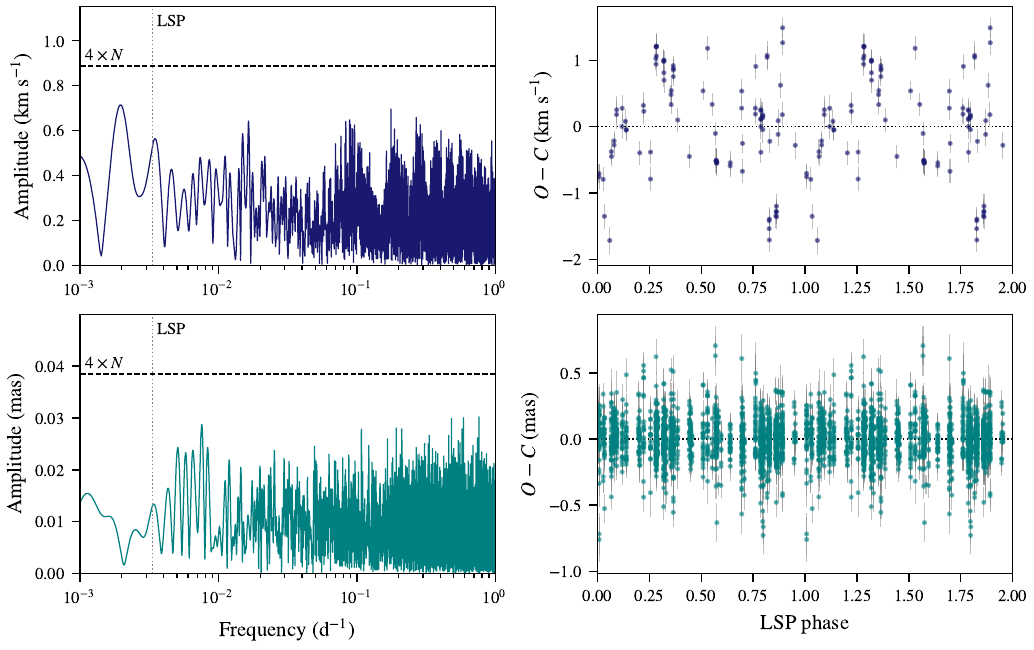}
\caption{Residuals of the \emph{Gaia} DR4 data from the joint fit of the RV and astrometric orbit. The top row shows RV residuals, while the bottom row shows AL astrometric residuals of individual CCD measurements. Left panels: amplitude spectra of the residuals. The dotted line marks the frequency of the LSP, and the dashed line marks four times the mean noise level, $N$, of each spectrum. Right panels: residuals folded with the LSP ephemeris used in Fig.~\ref{fig:LC_phased_LSP}.}
\label{fig:RV_astrometry_residuals}
\end{figure*}

The residuals of the CCD observations within a transit agree with their formal uncertainties, whereas the transit means scatter significantly more. Likewise, RVs taken less than a day apart agree with each other but deviate coherently from the Keplerian curve. We therefore modeled this excess noise as a random offset common to all measurements of a group, by including two jitter terms, $s_{\rm AL}$ and $s_{\rm RV}$, for astrometric and RV measurements, respectively. The final joint model thus has 16 free parameters: $\Delta\alpha^{*}$, $\Delta\delta$, $\varpi$, $\mu_{\alpha^{*}}$, $\mu_{\delta}$, $P_{\rm orb}$, $e$, $T_{\rm p}$, $\omega$, $a_0$, $i$, $\Omega$, $K_1$, $\gamma$, $s_{\rm AL}$, and $s_{\rm RV}$. We adopted uniform priors, except for an isotropic prior on the inclination (uniform in $\cos i$).

Starting from the \textit{Gaia} DR4 non-single-star orbit, we determined the maximum a posteriori solution with the Powell \citep{Powell1964} and Nelder-Mead \citep{NelderMead1965} algorithms, iteratively rejecting CCD observations that deviated from the model by more than $5\,(\sigma_k^2 + s_{\rm AL}^2)^{1/2}$, where $\sigma_k$ is the formal measurement error. This removed 31 of the 1\,637 CCD observations, leaving 1\,606 in 189 transits. No RV point was rejected. We then sampled the posterior with the affine-invariant ensemble sampler \citep{GoodmanWeare2010} implemented in \texttt{emcee} \citep{ForemanMackey2013}, using 64 walkers and 20\,000 steps, of which the first 1\,000 were discarded as burn-in. The corresponding cornerplot is presented in Appendix~\ref{app:cornerplot}. Table~\ref{tab:summary} lists the posterior medians with uncertainties from the 16th and 84th percentiles, together with quantities derived from the posterior samples ($a_0/\varpi$, $a_1\sin i$, $a_1/a_0$, and the mass function $f(M)$). Figure~\ref{fig:joint_fit} shows the best-fitting joint model, supplemented with the residuals from the fit. Interestingly, both the RV and astrometric residuals do not reveal any statistically significant periodic signal (Fig.~\ref{fig:RV_astrometry_residuals}), including the HD\,56159's LSP variability. However, this is not a definitive argument against the presence of an RV signal with an LSP period, as it could simply have a smaller amplitude than the intrinsic RV noise of the red giant.

\begin{figure*}[ht!]
    \centering
    \begin{minipage}[c]{1.1\columnwidth}
        \centering
        \includegraphics[width=\linewidth]{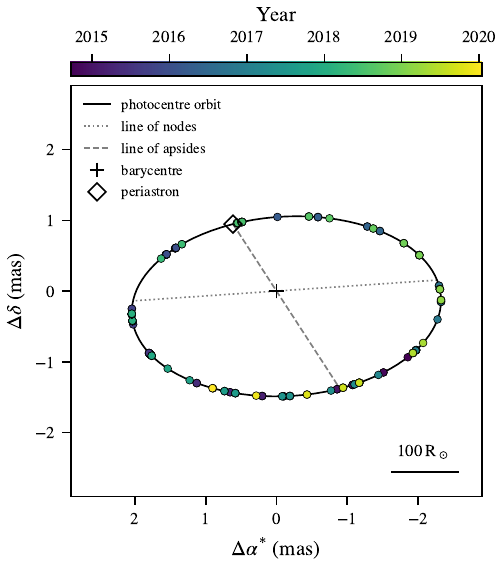}
    \end{minipage}
    \hfill
    \begin{minipage}[c]{0.9\columnwidth}
        \caption{Best-fitting photocenter orbit of HD\,56159 on the plane of the sky (north up, east left), relative to the system barycenter (cross). Circles mark the model positions at the epochs of the \textit{Gaia} DR4 transits used in the fit, color-coded by the time of observation. Because the AL measurements are one-dimensional, these are model positions, not actual measurements. The diamond marks periastron, and the dotted and dashed lines are the line of nodes and the line of apsides, respectively. The horizontal bar shows the angular size of $100\,{\rm R}_\odot$ at the distance implied by the fitted parallax. \label{fig:orbit_sky}}
    \end{minipage}
\end{figure*}

In turn, Fig.~\ref{fig:orbit_sky} shows the fitted orbit of the primary component on the plane of the sky. We wish to emphasize that the credibility of the Keplerian astrometric orbit is supported not only by its satisfactory phase coverage and its agreement with the RV curve (cf. $a_1/a_0\approx1$ in Table~\ref{tab:summary}), but also by its size. It is significantly larger than the typical radius of stars showing LSPs, on the order of $100\,{\rm R}_\odot$. There is therefore no possibility that any surface brightness fluctuations of the red giant in HD\,56159 could produce a photocenter motion exceeding its physical size.

\begin{figure*}[ht!]
\includegraphics[scale=1]{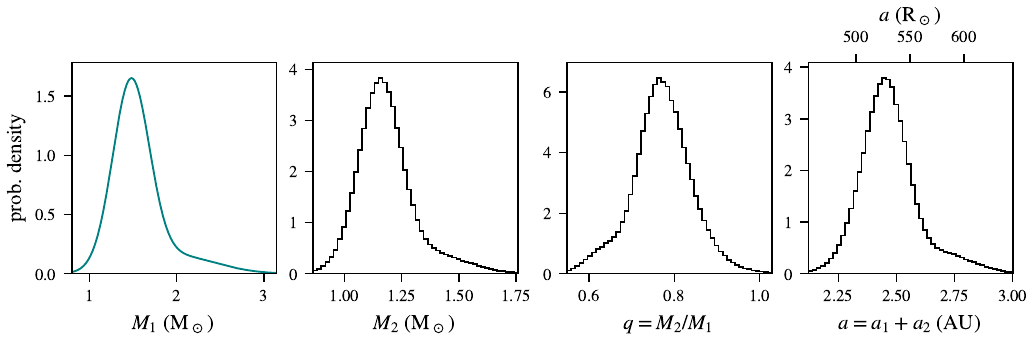}
\caption{Prior on the mass of the red giant in HD\,56159 (left), and the resulting
posterior distributions of the companion mass, $M_2$, the mass ratio,
$q$, and the semi-major axis of the relative orbit, $a$.}
\label{fig:m2qa_posteriors}
\end{figure*}

Finally, having the orbital solution and assuming a realistic prior on the mass of the primary component ($M_1$; Appendix~\ref{app:m1}), we determined the posterior distributions for the mass of the secondary component ($M_2$), the mass ratio ($q=M_2/M_1$), and the semi-major axis of the relative orbit ($a$). These are depicted in Fig.~\ref{fig:m2qa_posteriors}. As can easily be seen, the secondary component must be a star (probably the main-sequence one) with a mass comparable to the mass of the Sun, and therefore most likely also close to the mass of the primary component itself. Both components lie on a relatively tight and slightly eccentric orbit -- they are separated by only about 2.5\,AU, which corresponds to slightly more than 5 radii of the primary component.

\section{Non-binary origin of LSP in HD\,56159}\label{sec:discussion}
The following picture emerges from the previous section -- we are dealing with an LSP star that has a stellar companion with a period significantly different from the LSP (Table~\ref{tab:summary}). The ratio of these periods is not close to an integer or a simple fraction, since $P_{\rm orb}/P_{\rm LSP}=858.8/302.0\approx2.844$. Therefore, the HD\,56159's LSP must be unrelated to the aforementioned stellar companion. If we apply the customary binarity hypothesis as the source of the LSP to HD\,56159, we are faced with the Sisyphean task of constructing a triple system, in which the red giant is orbited by a sub-stellar companion on an orbit with period $P_{\rm LSP}$, and this ``inner'' system then has a tertiary component on an ``outer'' orbit whose parameters are given in Table~\ref{tab:summary}. It is evident, however, that such a configuration would be extremely tight and most likely dynamically unstable. To confirm this expectation quantitatively, we carried out the experiment described below.

\begin{figure}[ht!]
\includegraphics[scale=1]{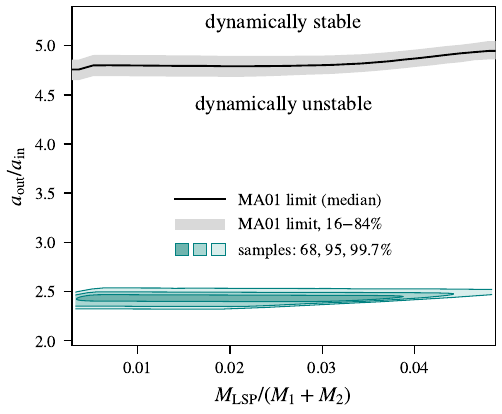}
\caption{Dynamical stability of HD\,56159 in the hypothesis that the LSP is 
caused by a low-mass companion on a 302-d circular orbit around the red 
giant, coplanar with the orbit of the stellar companion visible in \emph{Gaia} DR4. Teal contours enclose 68, 95, and 99.7\% of the Monte Carlo realizations. The black line and grey band show the median and the 16th\,--\,84th percentile range of the critical $a_{\rm out}/a_{\rm in}$ from the MA01 criterion. All realizations fall in the dynamically unstable region.}
\label{fig:stability}
\end{figure}

To test the dynamical stability of such a hypothetical triple system, we used 
the semi-analytical formalism from \cite[][MA01 hereafter]{MA01}. Their criterion follows 
from the condition for the onset of chaotic energy exchange between the inner 
and outer orbits, and its numerical constant was calibrated with three-body 
integrations. Written for the ratio of the semi-major axes, the triple is 
dynamically stable if
\begin{equation}
\frac{a_{\rm out}}{a_{\rm in}} > 2.8\,\left(1+q_{\rm out}\right)^{2/5}
\frac{\left(1+e_{\rm out}\right)^{2/5}}{\left(1-e_{\rm out}\right)^{6/5}}
\left(1-\frac{0.3\,i_{\rm mut}}{180^\circ}\right),
\label{eq:ma01}
\end{equation}
where $a_{\rm in}$ is the semi-major axis of the inner relative orbit (the red 
giant of mass $M_1$ and the hypothetical sub-stellar companion of mass $M_{\rm LSP}$), 
$a_{\rm out}$ and $e_{\rm out}$ are the semi-major axis and eccentricity of the 
outer relative orbit (the {\it Gaia} DR4 stellar companion of mass $M_2$ around the 
barycenter of the inner pair), $q_{\rm out}=M_2/(M_1+M_{\rm LSP})$ is the outer 
mass ratio, and $i_{\rm mut}$ is the mutual inclination of the two orbits. The 
last factor is a heuristic correction for non-coplanar orbits and equals unity 
in the coplanar case considered here. The criterion does not depend on the 
inner eccentricity. Although \cite{2022MNRAS.516.4146V} extended the MA01 formalism to non-zero inner-orbit eccentricity and significant mutual inclinations, in our specific case we expect a hypothetical circular, coplanar inner orbit (i.e., $e_{\rm in}=0$, $i_{\rm mut}=0$). Otherwise, a disruption of the system would be even ``more'' inevitable.

We assumed $P_{\rm in}=302$\,d (the LSP) and computed $a_{\rm in}$ and $a_{\rm out}$ from Kepler's third law with the masses $M_1+M_{\rm LSP}$ and $M_1+M_{\rm LSP}+M_2$, respectively. We evaluated Eq.~(\ref{eq:ma01}) for $10^6$ Monte Carlo realizations. In 
each, $P_{\rm out}$, $e_{\rm out}$, $K_1$, and $i$ were drawn from the posterior 
of the joint fit (Sect.~\ref{sec:gaiadr4}), $M_1$ from the TRILEGAL-based prior (Sect.~\ref{app:m1}), and $M_{\rm LSP}$ from a uniform distribution between 0.01 and 0.1\,${\rm M}_\odot$, which covers the brown dwarf\,/\,star boundary. Because the observed 859-d orbit would then describe the motion of the inner pair as a whole, $M_2$ was 
obtained from the mass function $f(M)=M_2^3\sin^3 i\,/\,(M_1+M_{\rm LSP}+M_2)^2$.

The results of our simulations described above are shown in Fig.~\ref{fig:stability}, where the distribution of the $a_{\rm out}/a_{\rm in}$ ratio forms an almost horizontal ``island'' at a value of $\approx$2.4, with a weak dependence on the mass ratio $M_{\rm LSP}/(M_1+M_2)$. It lies well below the region separating dynamically stable from unstable configurations. The hypothetical triple system is about twice as tight as it would need to be to remain stable on long-term timescales. We therefore conclude that the LSP in HD\,56159 cannot be caused by any interaction with a body having an orbital period equal (or close) to the observed LSP. This categorical conclusion is possible only because HD\,56159 has a stellar companion on a relatively close orbit, which imposes an effective constraint on the problem.

\section{Summary}\label{sec:summary}
HD\,56159 is one of the closest to Earth ($d\approx500$\,pc) and brightest ($V\approx7$\,mag) LSP stars with a photometric period of 302\,d (Fig.~\ref{fig:LC_phased_LSP}). Compared to other nearby variables of this type in the {\it Gaia} data, it had long stood out due to its large ${\rm RUWE}\approx7$. After the release of {\it Gaia} DR4 data, it turned out that its RV curve and the residuals of the epoch astrometry show the same prominent periodic signal with a period of about 860\,d (Figs.~\ref{fig:joint_fit}, \ref{fig:orbit_sky}), which is nevertheless not related to the LSP observed in photometry.

After performing joint fit to the RV curve and AL astrometry from {\it Gaia} DR4 using a  Keplerian model, we showed that the red giant in HD\,56159 has a stellar (possibly main-sequence) companion with a mass similar to that of the Sun (Fig.~\ref{fig:m2qa_posteriors}), on a slightly eccentric orbit ($e=0.1852\pm0.0086$) with period equal to $P_{\rm orb}=858.8\pm1.1$\,d (Table~\ref{tab:summary}). The presence of this component makes it impossible to construct a hypothetical triple system in which there would be an additional sub-stellar (or very low-mass stellar) component on an orbit with period equal to LSP. As we show in Fig.~\ref{fig:stability}, such a system would be extremely unstable in dynamical terms.

\section{Conclusions}\label{sec:conclusions}

\begin{figure*}[ht!]
\includegraphics[scale=0.9]{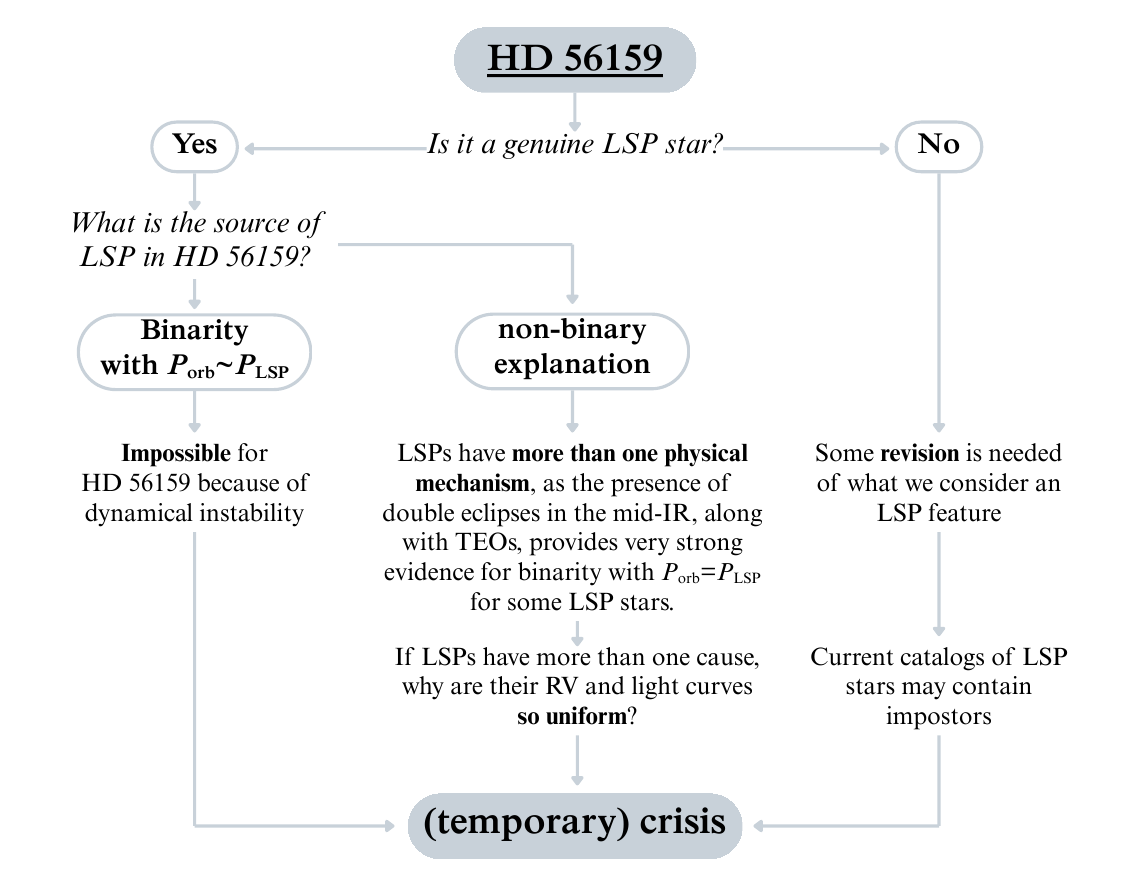}
\caption{Diagram illustrating the main conclusions of our work. Whichever line of reasoning we follow for the LSP observed in HD\,56159, we arrive at a crisis in the interpretation of this phenomenon. A detailed description of the diagram's significance can be found in Sect.~\ref{sec:conclusions}.}
\label{fig:chart}
\end{figure*}

Below, we describe in detail the conclusions arising from the facts presented in Sect.~\ref{sec:summary}. To aid in following our reasoning, we present its schematic in Fig.~\ref{fig:chart}. 

\begin{itemize}
    \item The presence of an LSP in HD\,56159 cannot be reconciled with the conventional binary model, in which the red giant is orbited by a less massive body with an orbital period matching the LSP. To the best of our knowledge, HD\,56159 is therefore the first case in which we can confidently rule out the binary hypothesis as the source of the LSP. This does not, however, exclude such a mechanism in a general sense, but only for HD\,56159 itself.
    \item Since the LSP in HD\,56159 cannot originate from binarity, the most reasonable assumption is that the variability is intrinsic to the red giant. Dipolar oscillatory convective modes are one possibility. On the other hand, some LSP phenomena almost certainly have their roots in binarity, as supported by ``double eclipses'' in mid-infrared light curves \citep{soszynski2021} and traces of TEOs in the distribution of the LSP-to-pulsation-period ratio \citep{2026arXiv261000471K}. Following this line of reasoning, we arrive at the conclusion that there must be more than one LSP mechanism. This in turn raises the question of why, if that is the case, the normalized light curves of LSP stars and their RV curves show such a high degree of homogeneity, as best evidenced by \cite{2026arXiv261107018S}. After all, with several formation mechanisms at play, a lack of such homogeneity would be much more natural.
    \item HD\,56159 has no component with an orbital period equal to the LSP, but it does harbor a stellar companion whose orbit is tight enough ($a\approx2.5$\,AU; Fig.~\ref{fig:m2qa_posteriors}) that we would expect it to form a dusty tail behind it, similar to those seen in theoretical hydrodynamic simulations \citep[e.g.,][]{decin2025}. However, in the ASAS and {\it Gaia} light curves of HD\,56159 we did not detect any significant periodic signal consistent with $P_{\rm orb}$. Is the absence of this signal due to an unfavorable orbital inclination angle ($i\approx55^\circ$; Fig.~\ref{fig:orbit_sky})? Or is there another reason? Regardless of the answer, HD\,56159 represents an excellent observational test case (or ``calibrator'') for hydrodynamic models of LSP variables that explain this phenomenon based on binarity. If the secondary component of HD\,56159 is dragging a dusty tail, it must satisfy certain conditions in order to stay unnoticed in the light curve.
    \item An alternative resolution to the HD\,56159 puzzle is simply to question its LSP nature. Nevertheless, we consider this unlikely, as we argue in Sect.~\ref{sec:hd56159}. If the periodic signal in the light curve of HD\,56159 is not an actual LSP, we may suspect that LSP star catalogs are contaminated by analogous cases that are deceptively similar to genuine LSPs. In such a scenario, there would be a need to supplement the existing diagnostic criteria for LSP with additional ones, in order to avoid misclassifications.
\end{itemize}

Whichever line of reasoning we follow for HD\,56159, we run into a certain ``interpretive crisis''. We leave its resolution to further research, however. One thing we note as certain –- the LSP phenomenon in this particular red giant cannot be caused by an orbiting companion.

\begin{acknowledgments}
We are indebted to the OGLE collaboration for the use of facilities of the Warsaw telescope at Las Campanas Observatory, Chile, for their permanent support and maintenance of the ASAS instrumentation and to the Observatories of the Carnegie Institution of Washington for providing the excellent site for the observations. We would like to thank Mr. Wayne Rosing who has kindly allocated space and provided support for ASAS instruments at The Faulkes Telescope North site on Haleakala, Maui, Hawaii in the years 2006-2017.

PKS, PI and DMS acknowledge support from ERC grant LSP-MIST (Grant Agreement No. 101040160). Funded by the European Union. Views and opinions expressed are however those of the authors only and do not necessarily reflect those of the European Union or the European Research Council. Neither the European Union nor the granting authority can be held responsible for them. This work has been funded by the National Science Centre, Poland, through grant 2022/45/B/ST9/00243 to IS.

This work has made use of data from the European Space Agency (ESA) mission
{\it Gaia} (\url{https://www.cosmos.esa.int/gaia}), processed by the {\it Gaia}
Data Processing and Analysis Consortium (DPAC,
\url{https://www.cosmos.esa.int/web/gaia/dpac/consortium}). Funding for the DPAC
has been provided by national institutions, in particular the institutions
participating in the {\it Gaia} Multilateral Agreement.
\end{acknowledgments}

%\begin{contribution}
%%This section gives authors the space to recognize author contributions. The text inside this environment is NOT counted towards the total word quanta. At a minimum, manuscripts are expected to include this text:

%% But authors are expected to provide more specific details, e.g. 
%%
%%SC was responsible for writing and submitting the manuscript.
%%WWM came up with the initial research concept and edited the manuscript.
%%OTS obtained the funding and edited the manuscript.
%%EBF provided the formal analysis and validation. He also edited the manuscript.
%%GEH Supervised the undergraduates, wrote the software and administers the project github and Zenodo repositories.
%%
%% Authors can use the Contributor Role Taxonomy (CRediT) at
%% for ideas on how write a good statement tailored to their needs.

%\end{contribution}

\facilities{ASAS, Gaia}

\software{NumPy \citep{harris2020array}, SciPy \citep{Virtanen2020}, Matplotlib \citep{Hunter:2007}, emcee \citep{ForemanMackey2013}, corner \citep{Foreman-Mackey2016}}


\appendix

\section{Cornerplot}\label{app:cornerplot}
\begin{figure*}[ht!]
\includegraphics[scale=1]{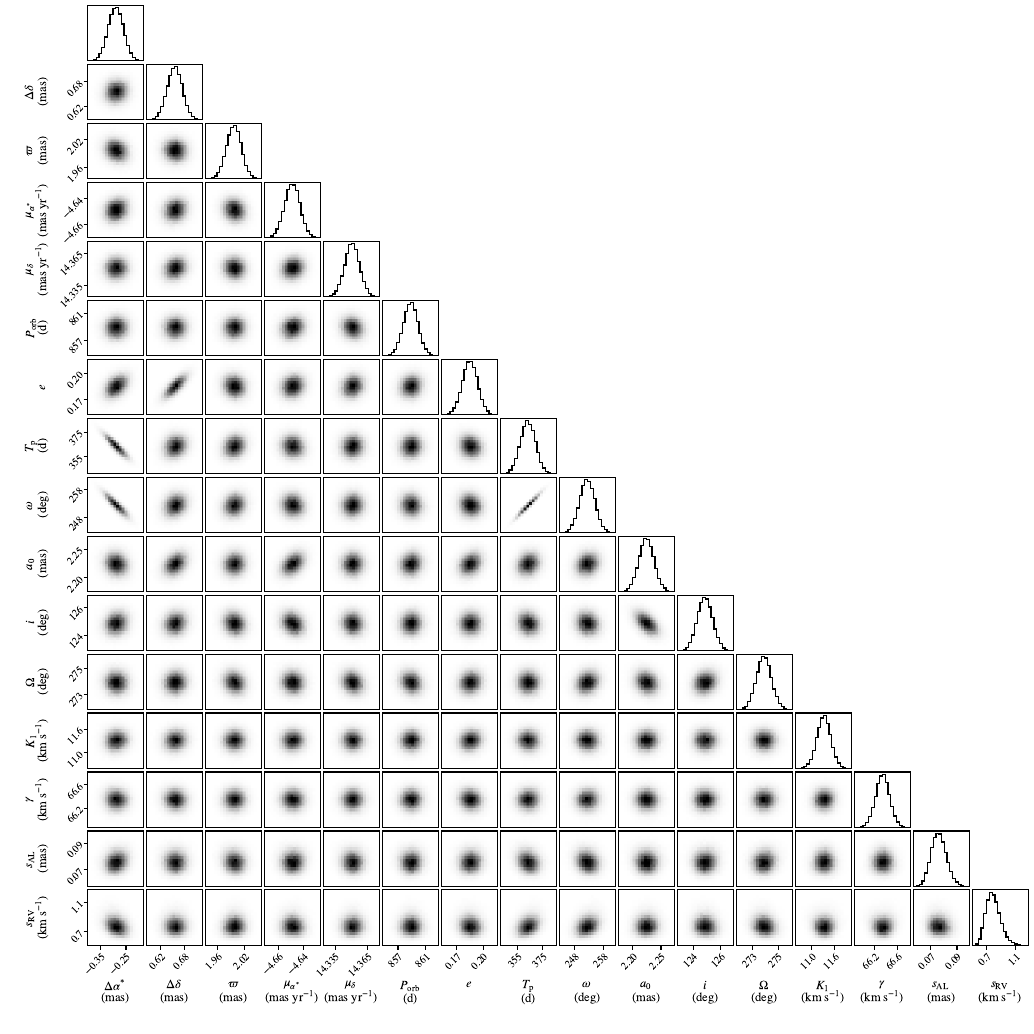}
\caption{Posterior distributions of the 16 free parameters of the joint RV and astrometric fit of HD\,56159. All symbols are defined in Sect.~\ref{sec:gaiadr4}. The time of periastron passage corresponds to $T_{\rm p}-{\rm J}2017.5$.}
\label{fig:cornerplot}
\end{figure*}

Here we present the corner plot in Fig.~\ref{fig:cornerplot}, corresponding to our joint fit from Sect.~\ref{sec:gaiadr4}. Apart from the self-explanatory correlation between $T_{\rm p}$ and $\omega$, and the pair of correlations related to the orientation of the orbit on the plane of the sky (namely, $T_{\rm p}$\,--\,$\Delta\alpha^\ast$ and $\omega$\,--\,$\Delta\alpha^\ast$), the solution is free of other correlations, as well as degeneracies.

\section{Prior distribution on $M_1$}\label{app:m1}
Because HD\,56159 is an SB1-type binary, its orbital solution constrains only
the mass function, and the mass of the red giant, $M_1$, has to be supplied as a
prior. We estimated this prior from a synthetic Milky Way population computed with
the population-synthesis code \texttt{TRILEGAL} \citep{Girardi2005,Girardi2012},
version~1.6, using its web interface\footnote{\url{https://stev.oapd.inaf.it/cgi-bin/trilegal_1.6}}. We simulated a field of about 50 square degrees centered on HD\,56159
($l = 235.85^\circ$, $b = -5.28^\circ$), complete to $K_s = 12$\,mag, with a distance-modulus resolution of 0.1\,mag. The Gaia DR4 kinematics of HD\,56159 suggest that it is a disk star, so we included only the thin and thick disks and switched off the halo and bulge components. We also switched off binaries and interstellar extinction. All other parameters of the Galaxy model were left at their \texttt{TRILEGAL}~v1.6 default values.

Then, we selected cool, luminous giants similar to HD\,56159 by imposing the following cuts: $T_{\rm eff} < 4000$\,K, $\log (L/{\rm L}_\odot) > 2$, and a true distance modulus $(m-M)_0 < 12$\,mag (i.e., $d \lesssim 2.5$\,kpc). We binned the current masses of these stars into $0.1\,M_\odot$ bins, normalized the histogram to a probability density over $0.8 \le M_1/{\rm M}_\odot \le 8$, and modeled it with the sum of two Gaussians,
\begin{equation}
p(M_1) = \sum_{k=1}^{2} A_k \exp\left[-\frac{(M_1-\mu_k)^2}{2\sigma_k^2}\right].
\label{eq:m1prior}
\end{equation}
The fit was a weighted non-linear least-squares one, with Poisson uncertainties on the bin counts. Bins without stars were given the uncertainty of one star. The best-fit parameters are $A_1 = 1.40 \pm 0.21\,{\rm M}_\odot^{-1}$, $\mu_1 = 1.478 \pm 0.022\,{\rm M}_\odot$, $\sigma_1 = 0.210 \pm 0.031\,{\rm M}_\odot$, and $A_2 = 0.14 \pm 0.10\,{\rm M}_\odot^{-1}$, $\mu_2 = 1.98 \pm 0.62\,{\rm M}_\odot$, $\sigma_2 = 0.46 \pm 0.28\,{\rm M}_\odot$. The first component carries 82\% of the probability and describes the peak of the distribution. The second mainly reproduces the extended high-mass tail. The final prior on $M_1$ is shown in the leftmost panel of Fig.~\ref{fig:m2qa_posteriors}.

%% For this sample we use BibTeX plus aasjournalv7.bst to generate the

\bibliography{references}
\bibliographystyle{aasjournalv7.1}



\end{document}